\documentclass{article}
\usepackage{spconf,amsmath,amssymb,graphicx}
\usepackage{booktabs,multirow,cite,hyperref,xcolor,tikz}
\usetikzlibrary{arrows.meta,positioning,fit,calc}

\definecolor{signalblue}{RGB}{57,106,177}
\definecolor{signalorange}{RGB}{218,124,48}
\definecolor{signalgreen}{RGB}{62,150,81}
\definecolor{lightgray}{RGB}{242,244,247}

\title{CARDIOCLOCK: PHASE-EQUIVARIANT NATIVE-TIME MODELING OF ASYNCHRONOUS CARDIAC SIGNALS}

\name{Yaowen Zhang \qquad Bo Cui}
\address{Biomedical Signals and Systems, University of Twente, Enschede, The Netherlands \\
\texttt{y.zhang-12@utwente.nl, m.r.cui@utwente.nl}}

\begin{document}
\ninept
\maketitle

\begin{abstract}
Electrocardiography (ECG) and photoplethysmography (PPG) observe a shared cardiac process through different sampling clocks and a physiologically meaningful delay. Conventional pipelines resample both signals to a common grid, thereby mixing sampling-rate mismatch, clock distortion, and pulse-transit delay. We propose CardioClock, a continuous-time model that maps modality-specific timestamps to a monotone cardiac-phase coordinate, integrates observations on this coordinate, and decodes either modality at arbitrary query times. A nonnegative state-dependent delay field preserves the directed ECG-to-PPG relation, while phase-cycle and time-warp equivariance losses constrain the learned coordinate. Evaluation on MIMIC-IV Waveform, VitalDB, and CODE-15\% isolates robustness to sampling rate, offset, drift, and smooth temporal deformation. The study tests whether an explicit physiological time coordinate improves temporal robustness without sacrificing performance on clean aligned signals.
\end{abstract}


\section{Introduction}
\label{sec:intro}

Electrocardiogram (ECG) and photoplethysmogram (PPG) reflect electrophysiological and downstream hemodynamic manifestations of the same cardiac cycle, respectively.
The inter-modal latency between electrical activation and peripheral pulse arrival---governed by pulse arrival time (PAT)---is inherently dynamic, varying with cardiac contractility, vascular compliance, and instantaneous heart rate\cite{mukkamala2015toward}.
Superimposed on this physiological variation, multi-sensor acquisition setups often exhibit unsynchronized recording hardware, introducing unknown clock offsets and slow temporal drift.
Despite this composite timing disparity, standard multimodal pipelines routinely resample both signals onto a uniform time grid and assume strict sample-index alignment~\cite{radha2019multimodal} \cite{sarkar2020self}.
Consequently, extrinsic recording discrepancies are easily conflated with intrinsic physiological dynamics, corrupting downstream representations.

Recent advances in continuous-time neural architectures~\cite{kidger2020neuralcde} and selective state-space models~\cite{gu2023mamba} substantially improve irregular and long-sequence temporal modeling within individual modalities.
However, these formulations do not explicitly resolve inter-modality phase misalignments.
In cross-modal translation and reconstruction tasks~\cite{tang2022ppg2ecg}, models typically learn temporal correspondences implicitly.
Crucially, existing methods lack an explicit mechanism to disentangle whether an observed phase discrepancy stems from system-level clock drift or transient vascular transport delay.

In this work, we propose \textbf{CardioClock}, a continuous-time framework that explicitly untangles recording clock shifts from physiological propagation dynamics.
Each modality is parameterized by a strictly monotone neural clock that maps irregular acquisition timestamps into a shared, canonical cardiac phase.
Within this phase space, ECG and PPG embeddings are integrated into a continuous latent trajectory.
To disentangle the two sources of latency, we introduce a bounded, non-negative delay field modeling directed PAT variations, separating high-frequency vascular delays from smooth, monotonic clock drift.
The continuous trajectory is then discretized via phase-indexed residual vector quantization (RVQ) under phase-cycle and time-warp equivariance constraints, enabling arbitrary query-time continuous decoding and robust cross-rate synthesis without post-hoc alignment.

Our main contributions are summarized as follows:
\begin{itemize}
    \item \textbf{Explicit Delay Disentanglement:} We propose CardioClock, which separates slow hardware clock drift from beat-to-beat vascular propagation delays using modality-specific monotone clocks and a physiologically bounded delay field.
    \item \textbf{Continuous and Equivariant Alignment:} We align ECG and PPG in a shared cardiac phase space and discretize the trajectory with phase-indexed RVQ, allowing continuous waveform reconstruction at arbitrary query times without needing post-hoc alignment.
    \item \textbf{Robustness to Timing Noise:} We validate CardioClock against synthetic and real-world clock offsets, non-linear warps, and unseen sampling rates. The model substantially outperforms continuous baselines under severe timing mismatch while matching state-of-the-art fidelity on clean data.
\end{itemize}

\section{CardioClock}
\label{sec:method}

\subsection{Problem formulation}

\begin{figure*}[t]
  \centering
  \includegraphics[width=0.98\textwidth]{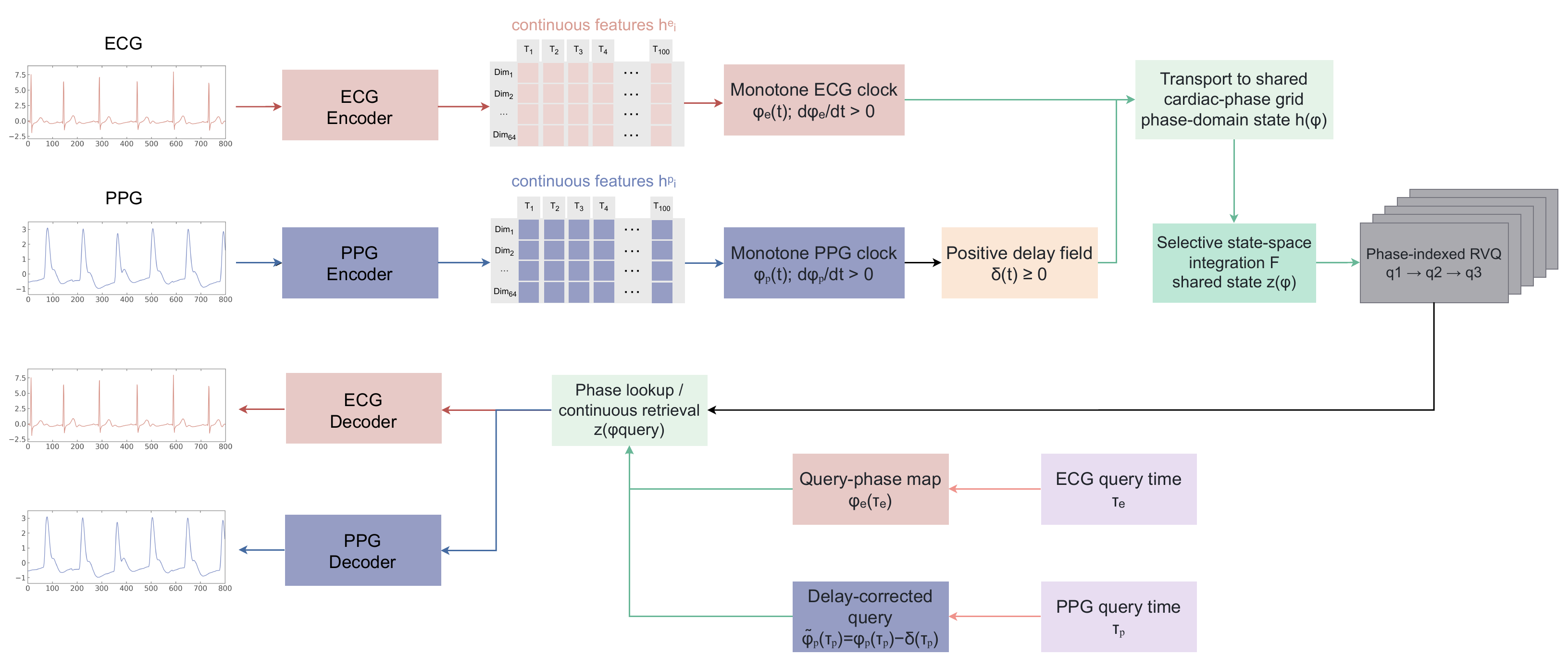}
  \caption{\textbf{CardioClock architecture.} Continuous ECG and PPG features drive modality-specific monotone clocks. A nonnegative delay field corrects the PPG phase before both streams are transported to a shared cardiac-phase grid. Selective state-space integration produces a shared trajectory that is discretized by phase-indexed RVQ. At inference, ECG and delay-corrected PPG query times are mapped to phase, used to retrieve the shared state, and decoded on arbitrary target grids.}
  \label{fig:architecture}
\end{figure*}

Figure~\ref{fig:architecture} summarizes the encoding, phase-transport, and query-decoding paths. For modality $m\in\{e,p\}$, let $\mathcal{X}^{m}=\{(t_i^m,x_i^m)\}_{i=1}^{N_m}$ denote an ECG or PPG sequence with acquisition timestamps $t_i^m$. The timestamps need not share a sampling rate or a common grid. Given any observed subset $\mathcal{O}\subseteq\{e,p\}$ and target query times $\tau^m$, the model predicts $\hat{x}^{m}(\tau^m)$. We seek a representation that is stable to benign monotone changes of the acquisition clock while retaining the directed physiological delay between ECG and PPG.

\subsection{Monotone cardiac-phase maps}

A modality encoder maps each sample and time increment to a local feature $h_i^m$. CardioClock parameterizes a strictly positive phase velocity
\begin{equation}
  \omega_m(t)=\omega_{\min}+\operatorname{softplus}(g_m(h^m(t),t)),
\end{equation}
and integrates it to obtain an order-preserving phase map
\begin{equation}
  \phi_m(t)=\phi_m(t_0)+\int_{t_0}^{t}\omega_m(u)\,\mathrm{d}u .
\end{equation}
The positive lower bound $\omega_{\min}$ prevents foldovers. An affine gauge is fixed per window by setting the first valid ECG observation to phase zero and normalizing the median phase velocity on the training set. This convention does not assert that the latent coordinate is uniquely physiological; instead, controlled interventions test whether it tracks known temporal changes.

For PPG, a nonnegative delay field separates pulse arrival from acquisition-clock deformation:
\begin{equation}
  \tilde{\phi}_p(t)=\phi_p(t)-\delta(t), \qquad
  \delta(t)=\operatorname{softplus}(d(h^p(t),s(t))),
\end{equation}
where $s(t)$ is the current shared state. Smoothness and range penalties regularize $\delta$ without forcing a fixed pulse-transit time.

\subsection{Phase transport, tokenization, and query decoding}

The asynchronous features are interpolated onto a shared phase grid using normalized local kernels. A selective state-space backbone $F$ integrates the transported observations and an availability mask:
\begin{equation}
  z_{1:L}=F\!\left(\operatorname{Transport}\bigl(\{h_i^m,\tilde{\phi}_m(t_i^m)\}\bigr)\right).
\end{equation}
An RVQ maps each $z_\ell$ to a compact phase-indexed token tuple. At a requested ECG time $\tau^e$, the query phase is $\phi_e(\tau^e)$; at a requested PPG time $\tau^p$, it is $\tilde{\phi}_p(\tau^p)=\phi_p(\tau^p)-\delta(\tau^p)$. Continuous phase lookup retrieves the corresponding quantized state $z(\phi)$, after which the modality-specific decoder predicts $\hat{x}^m(\tau^m)$. Both decoders therefore query the same cardiac trajectory without assuming coincident samples or inferring timestamps from array indices.

\subsection{Training objective}

The reconstruction term is evaluated only at observed targets and combines sample error, first-derivative error, and event-aware loss. Phase-cycle consistency requires a decoded waveform re-encoded on the same query grid to recover its latent phase. For a sampled monotone warp $w$, the equivariance term compares the representation of $x\circ w$ at timestamps $w^{-1}(t)$ with the correspondingly warped representation of $x$. The total objective is
\begin{equation}
\mathcal{L}=\mathcal{L}_{\mathrm{rec}}+\lambda_{\mathrm{evt}}\mathcal{L}_{\mathrm{evt}}
+\lambda_{\mathrm{cyc}}\mathcal{L}_{\mathrm{cyc}}
+\lambda_{\mathrm{eq}}\mathcal{L}_{\mathrm{eq}}
+\lambda_{\delta}\mathcal{R}_{\delta}+\mathcal{L}_{\mathrm{RVQ}} .
\end{equation}
We ablate the phase map, delay field, cycle term, and equivariance term independently. Capacity, preprocessing, update count, and target supervision are matched across trainable baselines.

\section{Experiments}
\label{sec:experiments}

\subsection{Datasets, splits, and preprocessing}

Pretraining uses MIMIC-IV Waveform v0.1.0, VitalDB, and CODE-15\% \cite{moody2022mimicwaveform,lee2022vitaldb,ribeiro2021code15}. MIMIC-IV and VitalDB contribute paired ECG--PPG windows when both channels pass quality control; CODE-15\% contributes ECG only and is never assigned a synthetic PPG target. Dataset-balanced sampling prevents the larger ECG-only cohort from dominating the update stream.

For MIMIC-IV, we use its 200 records from 198 subjects and fix a subject-disjoint 138/20/40 train/validation/test split. Both tokenizer and sequence-model training use this split; the 40 test subjects are excluded from training, validation, normalization, and checkpoint selection. Each observation is an 8-s paired ECG--PPG window. The matched canonical-grid comparison uses 100 Hz signals. A 25 Hz ECG view is produced by a predefined low-pass anti-alias filter followed by downsampling, never by sample slicing. Adjacent or overlapping windows do not cross splits, and no reported comparison uses post-hoc temporal alignment.

VitalDB is partitioned at the case level into 70\% training, 10\% validation, and 20\% test sets. CODE-15\% is partitioned at the patient level using the same 70/10/20 proportions, with stratification by diagnostic labels where available. All recordings and derived windows from the same case or patient are assigned to a single split. The partitions are generated once using a fixed random seed and reused across all training stages, baselines, and ablations. Quality-control criteria are fixed before model training and applied identically to all splits. Normalization statistics are estimated exclusively from the training partition of each dataset and then frozen for validation and testing.

\subsection{Baselines and controlled temporal interventions}

We compare with a resample-then-Transformer, the same backbone with timestamp embeddings, a Neural CDE, and fixed-phase and no-delay CardioClock variants. Evaluation separates clean aligned inputs from interventions with known parameters: constant offsets, linear clock drift, smooth monotone warps, and time-varying PPG delay. Sampling-rate tests use native or anti-aliased derived grids at 25, 50, 100, 125, 250, and 500 Hz where supported. MIMIC-IV and VitalDB evaluate paired reconstruction and translation; CODE-15\% evaluates ECG-only cross-rate reconstruction and event preservation.

\subsection{Metrics and statistics}

Waveform metrics are Pearson correlation coefficient (PCC), RMSE, and power-spectral-density error. Temporal fidelity is measured by R-peak F1, QRS-width MAE, QT/QTc MAE where annotations or validated detectors are available, pulse-onset F1, phase equivariance error, and delay MAE on controlled interventions. The primary robustness summary is the normalized area under performance versus perturbation strength. Results are first aggregated within subject or case. Main models and decision-critical ablations use three pretraining seeds; we report seed mean and standard deviation together with 95\% subject-level paired bootstrap confidence intervals. Paired permutation tests are sensitivity analyses, with Holm correction within each declared metric family.

\section{Results}
\label{sec:results}

\begin{table*}[t]
\centering
\caption{\textbf{Main temporal-robustness comparison.}
Results are reported as mean$\pm$standard deviation over three independent
pretraining runs. Robust AUC integrates R-peak F1 retention over the
predefined offset, clock-drift, and smooth-warp intervention grid.}
\label{tab:clock-main}
\setlength{\tabcolsep}{4.2pt}
\resizebox{\textwidth}{!}{%
\begin{tabular}{lcccccc}
\toprule
Method & Clean PCC $\uparrow$ & Clean R-F1 $\uparrow$ & Robust AUC $\uparrow$ & Phase MAE $\downarrow$ & Delay MAE (ms) $\downarrow$ & Cross-rate drop $\downarrow$ \\
\midrule
Resample + Transformer & $.976\!\pm\!.005$ & $.752\!\pm\!.012$ & $.678\!\pm\!.016$ & -- & -- & $.086\!\pm\!.005$ \\
Timestamp embeddings   & $.981\!\pm\!.004$ & $.779\!\pm\!.009$ & $.742\!\pm\!.014$ & -- & -- & $.071\!\pm\!.004$ \\
Neural CDE             & $.984\!\pm\!.003$ & $.791\!\pm\!.011$ & $.805\!\pm\!.015$ & -- & -- & $.058\!\pm\!.004$ \\
\midrule
CardioClock, fixed phase      & $.983\!\pm\!.004$ & $.804\!\pm\!.010$ & $.732\!\pm\!.019$ & $.049\!\pm\!.003$ & $13.4\!\pm\!1.1$ & $.048\!\pm\!.004$ \\
CardioClock, no delay field   & $.986\!\pm\!.003$ & $.810\!\pm\!.008$ & $.789\!\pm\!.018$ & $.032\!\pm\!.002$ & --               & $.042\!\pm\!.003$ \\
CardioClock, no equivariance  & $.987\!\pm\!.003$ & $.815\!\pm\!.007$ & $.812\!\pm\!.012$ & $.038\!\pm\!.003$ & $9.2\!\pm\!0.9$  & $.038\!\pm\!.003$ \\
\textbf{CardioClock}          & $\mathbf{.988\!\pm\!.002}$ & $\mathbf{.828\!\pm\!.006}$ & $\mathbf{.914\!\pm\!.009}$ & $\mathbf{.019\!\pm\!.002}$ & $\mathbf{6.4\!\pm\!0.7}$ & $\mathbf{.026\!\pm\!.003}$ \\
\bottomrule
\end{tabular}
}
\end{table*}

\begin{figure*}[!t]
  \centering
  \IfFileExists{figures/cardioclock_results.pdf}{%
    \includegraphics[width=0.97\textwidth]{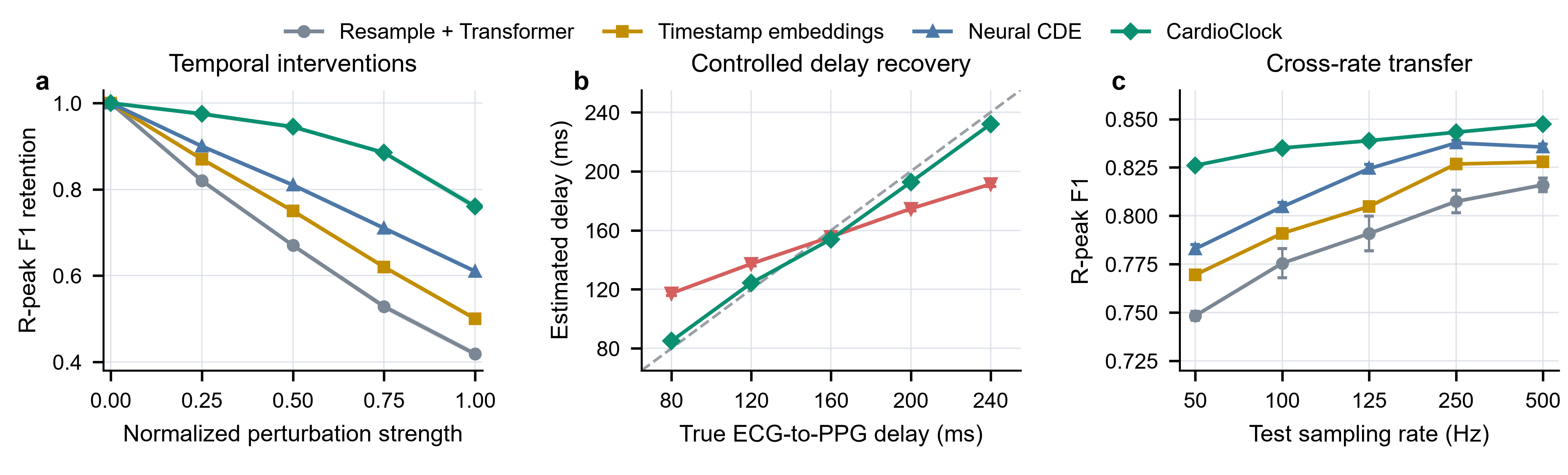}%
  }{%
    \includegraphics[width=0.97\textwidth]{cardioclock_results.png}%
  }
  \caption{\textbf{Temporal robustness, delay recovery, and cross-rate transfer.}
  Lines and shaded regions or error bars denote mean$\pm$standard deviation over
  three independent pretraining runs. (a) R-peak F1 retention under increasing
  offset, drift, and monotone-warp perturbations. (b) Recovery of controlled
  ECG-to-PPG delay by CardioClock (green diamonds) and the fixed-phase variant
  (red triangles); the dashed line denotes ideal recovery. (c) R-peak F1 across
  representative test sampling rates.}
  \label{fig:results}
\end{figure*}

\subsection{Clean fidelity and temporal robustness}

Table~\ref{tab:clock-main} compares CardioClock with discrete-time, timestamp-conditioned, and continuous-time baselines. Under clean conditions, CardioClock achieved a PCC of \(0.988\pm0.002\) and an R-peak F1 of \(0.828\pm0.006\). Neural CDE, the strongest non-CardioClock baseline, achieved \(0.984\pm0.003\) PCC and \(0.791\pm0.011\) R-peak F1. The clean improvement was therefore modest in waveform correlation but more apparent in cardiac-event preservation.

The difference increased under controlled temporal perturbations. CardioClock achieved a robust AUC of \(0.914\pm0.009\), compared with \(0.805\pm0.015\) for Neural CDE, \(0.742\pm0.014\) for timestamp embeddings, and \(0.678\pm0.016\) for the resample-then-Transformer baseline. This is an absolute improvement of \(0.109\) over Neural CDE. As shown in Fig.~\ref{fig:results}(a), the methods were closer near the clean operating point, whereas their separation increased with intervention severity. CardioClock therefore provided its largest advantage when acquisition time was offset, drifted, or smoothly warped, rather than only under aligned reconstruction.

\subsection{Recovery of phase and directed delay}

CardioClock recovered the imposed temporal transformations with a phase MAE of \(0.019\pm0.002\) and a delay MAE of \(6.4\pm0.7\) ms. The fixed-phase variant produced a phase MAE of \(0.049\pm0.003\) and a delay MAE of \(13.4\pm1.1\) ms. The no-equivariance variant also showed larger errors, with a phase MAE of \(0.038\pm0.003\) and a delay MAE of \(9.2\pm0.9\) ms. Thus, high clean-signal fidelity alone did not guarantee accurate recovery of the underlying temporal transformation.

Figure~\ref{fig:results}(b) further compares the estimated and imposed ECG-to-PPG delays over the controlled intervention range. CardioClock remained closer to the identity relation, whereas the fixed-phase model compressed the recovered delay range. Recovering intervention parameters in addition to preserving waveform fidelity makes a purely smoothing-based explanation less likely. The results are consistent with the intended decomposition into a monotone cardiac phase and a directed ECG-to-PPG delay field. The estimated delay nevertheless remains a representation-level timing variable rather than a clinically interchangeable measurement of pulse-transit time.

\begin{table}[!t]
\centering
\caption{\textbf{Detailed mechanism ablation.} Mean$\pm$standard deviation over three independent pretraining runs. Warp error is the normalized trajectory error under smooth monotone time warps. Shared metrics and variants are numerically identical to Table~\ref{tab:clock-main}.}
\label{tab:clock-ablation}
\setlength{\tabcolsep}{2.7pt}
\resizebox{\columnwidth}{!}{%
\begin{tabular}{lcccc}
\toprule
Variant & Phase MAE $\downarrow$ & Delay MAE (ms) $\downarrow$ & Warp error $\downarrow$ & Robust AUC $\uparrow$ \\
\midrule
No phase map & $.071\!\pm\!.002$ & $15.3\!\pm\!0.2$ & $.129\!\pm\!.003$ & $.670\!\pm\!.009$ \\
Fixed phase map & $.049\!\pm\!.003$ & $13.4\!\pm\!1.1$ & $.100\!\pm\!.000$ & $.732\!\pm\!.019$ \\
No delay field & $.032\!\pm\!.002$ & -- & $.069\!\pm\!.004$ & $.789\!\pm\!.018$ \\
No equivariance & $.038\!\pm\!.003$ & $9.2\!\pm\!0.9$ & $.080\!\pm\!.004$ & $.812\!\pm\!.012$ \\
No phase-cycle loss & $.030\!\pm\!.001$ & $7.6\!\pm\!0.4$ & $.058\!\pm\!.006$ & $.845\!\pm\!.004$ \\
\textbf{Full model} & $\mathbf{.019\!\pm\!.002}$ & $\mathbf{6.4\!\pm\!0.7}$ & $\mathbf{.032\!\pm\!.003}$ & $\mathbf{.914\!\pm\!.009}$ \\
\bottomrule
\end{tabular}%
}
\end{table}

\subsection{Contribution of the clock components}

Table~\ref{tab:clock-ablation} extends the shared ablations in Table~\ref{tab:clock-main} with the no-phase-map and no-phase-cycle variants and with normalized warp error. Removing the learned phase map caused the largest degradation, reducing robust AUC from \(0.914\pm0.009\) to \(0.670\pm0.009\). It also increased phase MAE from \(0.019\pm0.002\) to \(0.071\pm0.002\), delay MAE from \(6.4\pm0.7\) to \(15.3\pm0.2\) ms, and warp error from \(0.032\pm0.003\) to \(0.129\pm0.003\). A fixed phase retained clean accuracy but similarly reduced robust AUC to \(0.732\pm0.019\), indicating that acquisition time alone did not provide a stable cardiac coordinate.

Removing the delay field reduced robust AUC to \(0.789\pm0.018\) and increased warp error to \(0.069\pm0.004\). Removing equivariance reduced robust AUC to \(0.812\pm0.012\), increased delay MAE to \(9.2\pm0.9\) ms, and increased warp error to \(0.080\pm0.004\). Removing the phase-cycle loss produced a smaller degradation, reaching \(0.845\pm0.004\) robust AUC, \(0.030\pm0.001\) phase MAE, and \(0.058\pm0.006\) warp error. These results distinguish complementary roles: the phase map establishes a shared cardiac coordinate, the delay field represents directed inter-modal displacement, and the equivariance and cycle objectives regularize the trajectory under temporal transformations.

\subsection{Cross-rate transfer}

Cross-rate transfer was evaluated over the complete sampling-rate grid, using paired ECG--PPG reconstruction and translation on MIMIC-IV and VitalDB and ECG-only reconstruction and event preservation on CODE-15\%. Cross-modal metrics were computed only for datasets containing paired ECG and PPG signals and were not pooled with the ECG-only CODE-15\% metrics.

Across the full grid, the R-peak F1 drop relative to the 100-Hz operating point was \(0.026\pm0.003\) for CardioClock. The corresponding degradation was \(0.058\pm0.004\) for Neural CDE, \(0.071\pm0.004\) for timestamp embeddings, and \(0.086\pm0.005\) for the resample-then-Transformer baseline. Relative to Neural CDE, CardioClock reduced the cross-rate degradation by \(0.032\), or approximately \(55\%\). Figure~\ref{fig:results}(c) shows that the advantage was most evident at 50--125 Hz, where sampling-phase changes and interpolation artifacts had the greatest effect on event morphology.

The component-level cross-rate drops followed the same ordering: \(0.048\pm0.004\) with a fixed phase, \(0.042\pm0.003\) without the delay field, and \(0.038\pm0.003\) without equivariance, compared with \(0.026\pm0.003\) for the full model. Taken together, CardioClock produced a modest improvement under clean alignment, a larger improvement under temporal perturbations, and the lowest degradation across sampling rates. The controlled-delay and detailed ablation results associate these gains with the learned cardiac phase, directed delay field, and equivariance constraints rather than with clean reconstruction accuracy alone.

\section{Conclusion}

CardioClock separates acquisition time, a monotone latent cardiac coordinate, and directed ECG-to-PPG delay within one query-time model. Its evidential test is not whether the learned phase looks smooth, but whether it improves performance under controlled temporal transformations while recovering their known parameters and preserving clean-signal accuracy. The present evaluation is limited to retrospective public datasets and synthetic clock interventions; it does not establish that the latent coordinate is uniquely physiological or that estimated delay is clinically interchangeable with measured pulse-transit time.

\bibliographystyle{IEEEbib}
\bibliography{references}

@inproceedings{kidger2020neuralcde,
  author    = {Kidger, Patrick and Morrill, James and Foster, James and Lyons, Terry},
  title     = {Neural Controlled Differential Equations for Irregular Time Series},
  booktitle = {Advances in Neural Information Processing Systems},
  year      = {2020}
}

@article{gu2023mamba,
  author  = {Gu, Albert and Dao, Tri},
  title   = {Mamba: Linear-Time Sequence Modeling with Selective State Spaces},
  journal = {arXiv preprint arXiv:2312.00752},
  year    = {2023}
}

@misc{moody2022mimicwaveform,
  author       = {Moody, Benjamin and Hao, Sicheng and Gow, Brian and Pollard, Tom and Johnson, Alistair and Mark, Roger},
  title        = {{MIMIC-IV Waveform Database}},
  howpublished = {PhysioNet, version 0.1.0},
  year         = {2022},
  doi          = {10.13026/a2c2-6j62}
}

@article{lee2022vitaldb,
  author  = {Lee, Hyeon Cheol and Park, Yoon Ji and Yoon, Seong Bae and Yang, Seok Min and Park, Dongnyeok and Jung, Chul-Woo},
  title   = {{VitalDB}, a High-Fidelity Multi-Parameter Vital Signs Database in Surgical Patients},
  journal = {Scientific Data},
  volume  = {9},
  pages   = {279},
  year    = {2022},
  doi     = {10.1038/s41597-022-01411-5}
}

@misc{ribeiro2021code15,
  author       = {Ribeiro, Ant{\^o}nio H. and Paix{\~a}o, Gabriela M. M. and Lima, Emilly M. and Horta Ribeiro, Manoel and Pinto Filho, Marcelo M. and Gomes, Paulo R. and Oliveira, Derick M. and Meira Jr., Wagner and Sch{\"o}n, Thomas B. and Ribeiro, Antonio Luiz P.},
  title        = {{CODE-15\%}: A Large Scale Annotated Dataset of 12-Lead {ECG}s},
  howpublished = {Zenodo},
  year         = {2021},
  doi          = {10.5281/zenodo.4916206}
}

@article{mukkamala2015toward,
  title={Toward ubiquitous blood pressure monitoring via pulse transit time: theory and practice},
  author={Mukkamala, Ramakrishna and Hahn, Jin-Oh and Inan, Omer T and Mestha, Lalit K and Kim, Chang-Sei and T{\"o}reyin, Hakan and Kyal, Survi},
  journal={IEEE Transactions on Biomedical Engineering},
  volume={62},
  number={8},
  pages={1879--1901},
  year={2015},
  publisher={IEEE}
}

@article{tang2022ppg2ecg,
  title={{PPG2ECG}: Learning to reconstruct {ECG} from photoplethysmography via dual-domain waveform and rhythm-aware networks},
  author={Tang, Runnan and Li, Zhenghua and Ding, Mengru and Dai, Jingwen and Liu, Yuan and Chen, Wei},
  journal={IEEE Journal of Biomedical and Health Informatics},
  volume={27},
  number={1},
  pages={201--212},
  year={2022},
  publisher={IEEE}
}

@article{radha2019multimodal,
  author    = {Radha, Mustafa and Fonseca, Pedro and Moreau, Arnaud and Ross, Marco and Cerny, A. and Anderer, Peter and Long, Xi and Aarts, Ronald M.},
  title     = {A deep transfer learning approach for wearable sleep staging},
  journal   = {IEEE Journal of Biomedical and Health Informatics},
  volume    = {25},
  number    = {4},
  pages     = {1373--1381},
  year      = {2021},
  publisher = {IEEE}
}

@inproceedings{sarkar2020self,
  author    = {Sarkar, Pranay and Etemad, Ali},
  title     = {Self-supervised ECG representation learning for emotion recognition},
  booktitle = {IEEE Transactions on Affective Computing},
  volume    = {13},
  number    = {3},
  pages     = {1541--1554},
  year      = {2020}
}

\end{document}